\documentclass[reqno,11pt]{article}
\usepackage[top=1.0 in,bottom=1.0 in,left=1.0 in,right=1.0 in]{geometry}
\usepackage{amsmath,amssymb,amsthm,amsfonts,bm,graphicx,color,cite}
\usepackage[colorlinks,linkcolor=blue,citecolor=blue]{hyperref}
\usepackage[T1]{fontenc}
\usepackage{lmodern}
\numberwithin{equation}{section}

\newtheorem{remark}{Remark}
\newtheorem{definition}{Definition}
\theoremstyle{definition}

\theoremstyle{plain}

\newcommand{\wt}{\widetilde}
\newcommand{\wh}{\widehat}
\newcommand{\wb}{\overline}
\newcommand{\ut}[1]{\underset{\sim}{#1}}
\newcommand{\bM}{\boldsymbol M}
\newcommand{\bI}{\boldsymbol I}
\newcommand{\bJ}{\boldsymbol J}
\newcommand{\e}{\mathrm e}

\allowdisplaybreaks

\title{On negative-order dispersion relations of elliptic solitons}
\author{Qing-ping Lu$^{1,3}$, ~~ Ying-ying Sun$^{2}$, ~~Da-jun Zhang$^{1,3}$\footnote{
Corresponding author.  Email:  djzhang@staff.shu.edu.cn}\\
 [5pt]
{\small $^{1}$Department of Mathematics, Shanghai University, Shanghai 200444,    China} \\
{\small $^{2}$Department of Mathematics, University of Shanghai for Science and Technology,
Shanghai 200093, China}\\
{\small $^{3}$Newtouch Center for Mathematics of Shanghai University,  Shanghai 200444, China}\\
}

\date{\today}

\begin{document}
\maketitle

\begin{abstract}
In this paper we explain how negative-order dispersion relations
of elliptic solitons are defined,
through examining skew continuum limits of the discrete AKP equation
and its elliptic solitons.
The investigation is based on the fact
that the fully discrete two-dimensional Toda equation is the skew deformed discrete AKP equation.

\begin{description}
\item[Keywords:] elliptic soliton, negative-order dispersion relation, two-dimensional Toda lattice,
discrete AKP equation,  continuum limit
\end{description}

\end{abstract}


\section{Introduction}\label{sec-1}

By ``elliptic solitons'' we mean the soliton solutions with an elliptic background.
This differs from the same name termed by J.-L. Verdier \cite{Ver-1988},
which describes elliptic solutions, cf. \cite{Kri-1980},
but does not characterize scattering of solitons
since they are independent of dispersion relations \cite{Ver-1988}.
One can refer to Appendix C of  \cite{LSZ-Non-2025} for a brief review
of Verdier's ``elliptic solitons''.
The elliptic solitons of our interests have been constructed in 1970s
for the KdV equation \cite{KM-1974,Wahl-1976}.
Later, the elliptic solitons were extended to the integrable
discrete quadrilateral equations \cite{NA-IMRN-2010}
and 3-dimensional (3D) lattice equations \cite{YN-JMP-2013}.
Then, the concept of `elliptic $N$th root of unity' was introduced \cite{NSZ-CMP-2023}
to describe positive-order dispersion relations of elliptic solitons
and elliptic direct linearsation scheme was established.
Meanwhile, the bilinear approach for elliptic solitons was formulated \cite{LZ-JNS-2022,LZ-2024}.
More recently, the Sato's approach \cite{Kak-arx-2023,Nak-SIGMA-2026},
the Gel'fand-Levitan-Marchenko equation \cite{LSZ-Non-2025}
and the Kadomtsev-Petviashvili (KP)-Toda reduction \cite{SF-arxiv-2026-1,SF-arxiv-2026-2}
 were also extended to elliptic solitons.

For the KP hierarchy,
the plane wave factor of its elliptic soliton solutions is characterized by the function  \cite{LZ-JNS-2022}
\begin{equation}\label{pwf-kp}
\rho=\frac{\sigma(x+k)}{\sigma(x)\sigma(k)}\mathrm{exp}
\left[\sum^{\infty}_{s=1}(-1)^{s-1}\frac{\partial_k^{s-1}\zeta(k)}{(s-1)!}t_s\right],
\end{equation}
where $\sigma(k)$ and $\zeta(k)$  are Weierstrass functions.
Since $\zeta(k)\sim k^{-1}$ as $k\to 0$, the exponential  in
\eqref{pwf-kp} has the `principal' part
$\exp[\sum_{s\ge1}t_s/k^s]$,
which corresponds to the dispersion
relation for classical solitons, i.e. $\mathrm{exp}[{\sum_{s=1}^{\infty}\lambda^st_s}]$
with  $k^{-1}\to \lambda$.
It is, however, difficult to extend this correspondence to negative-order
dispersion relations.

In this paper, we focus on characterizing negative-order dispersion relations for
elliptic solitons
through investigating elliptic solitons of the 2D Toda equation,
which contains both positive and negative orders dispersion relations.
The investigation is based on a simple fact: the fully discrete 2D Toda lattice equation
is nothing but a skew deformation of Hirota's
discrete analogue of a generalized Toda equation \cite{H-DAGTE-1981}
(or Hirota's discrete AKP equation  or the Hirota-Miwa equation \cite{Miwa-PJA-1982}),
cf. \cite{DJM-JPSJ-1982-II}.
Thus, by taking skew continuum limits of the discrete AKP equation together with its elliptic solitons,
one can get elliptic solitons for the 2D Toda equation,
from which we can identify the first order negative dispersion relation.
We will go further to formulate  high order negative dispersion relations
for elliptic solitons.

The paper is organized as follows.
In Section \ref{sec-2} we recall the connection between the fully discrete AKP equation
and 2D Toda equation, describing how skew continuum limits are implemented,
and soliton solutions for the semi-discrete 2D Toda equation and
2D Toda equation are presented.
In Section \ref{sec-3} we apply continuum limits to the case of elliptic solitons.
From the obtained elliptic soliton solutions of the
2D Toda equation, we define negative-order dispersion relations
for elliptic solitons.
Finally, concluding remarks are provided in Section \ref{sec-4}.

\section{Discrete AKP and discrete 2D Toda lattice}\label{sec-2}

In this section we recall the simple connection between
Hirota's discrete AKP and discrete 2D Toda lattice, their solutions
and continuum limits.

\subsection{Hirota's discrete AKP equation}\label{sec-2-1}

The parameter-free bilinear lattice KP equation reads \cite{H-DAGTE-1981}
\begin{equation}
\widetilde{\tau}\widehat{\overline{\tau}}
+\widehat{\tau}\widetilde{\overline{\tau}}
+\overline{\tau}\widehat{\widetilde{\tau}}=0,
\label{eq:parameter-free-kp}
\end{equation}
which is a 3D lattice equation that is consistent in 4D space \cite{ABS-2012}.
Here $\tau=\tau(n_1,n_2,n_3)$, $(n_1,n_2, n_3)\in\mathbb Z^3$,
and the tilde, hat and bar shifts notations defined by
\begin{equation*}
\wt{\tau}=\tau(n_1+1,n_2,n_3),\qquad
\wh{\tau}=\tau(n_1,n_2+1,n_3),\qquad
\wb{\tau}=\tau(n_1,n_2,n_3+1).
\end{equation*}
This equation is also known as
discrete analogue of a generalized Toda equation (DAGTE) \cite{H-DAGTE-1981},
the discrete KP equation \cite[equation (N-1)]{DJM-JPSJ-1982-II},
the discrete AKP equation, the Hirota equation or the Hirota-Miwa equation.
Note that its coefficients can be arbitrary nonzero numbers $A, B, C$
through the gauge transformation (cf. \cite[equation (2.5)]{Nimmo-JPA-1997})
\begin{equation}
\tau(n_1,n_2,n_3)\longmapsto
A^{n_2n_3}B^{n_1n_3}C^{n_1n_2}\tau(n_1,n_2,n_3).
\label{eq:kp-gauge}
\end{equation}
In particular, when $A=q-r, B=r-p, C=p-q$,
one gets Miwa's version \cite{Miwa-PJA-1982}:
\begin{equation}
(q-r)\widetilde{\tau}\widehat{\wb{\tau}}
+(r-p)\widehat{\tau}\widetilde{\wb{\tau}}
+(p-q)\wb{\tau}\widehat{\widetilde{\tau}}=0,
\label{eq:lpKP}
\end{equation}
where $p,q,r$ serve as (distinct nonzero) lattice parameters in the $n_1$-, $n_2$- and $n_3$-directions, respectively.
This is equation (N-1) given in \cite{DJM-JPSJ-1982-II}
(with $(a,b,c)=(p^{-1},q^{-1},r^{-1})$), where it is called the discrete KP equation.

Equation \eqref{eq:lpKP} has been well studied and there are many literatures about its soliton solutions.
Here we present the solution in Cauchy-matrix form \cite{HJN-book-2016}:
\begin{subequations} \label{eq:rat-discrete-solution}
\begin{equation}\label{tau-sol}
 \tau=\det(\bI_N+\bM\bJ)=\det(\bI_{N'}+\bJ\bM),
\end{equation}
where $\bI_N$ stands for the $N$th order identity matrix,
\begin{equation}\label{M}
\bM=(M_{ij})_{N\times N'},~~~
 M_{ij}=\frac{\rho_i\nu_j}{k_i-l_j},\quad  k_i,l_j\in \mathbb{C}, ~~
 i=1,\ldots,N,\quad j=1,\ldots,N',
\end{equation}
 $\bJ$ is an arbitrary $N'\times N$ constant matrix,
and  $\rho_i,\nu_j$ are defined by
\begin{equation}
 \rho_i=(p-k_i)^{n_1}(q-k_i)^{n_2}(r-k_i)^{n_3}\rho_i^{(0)},\qquad
 \nu_j=(p-l_j)^{-n_1}(q-l_j)^{-n_2}(r-l_j)^{-n_3}\nu_j^{(0)},
 \label{eq:rat-plane-waves}
\end{equation}
\end{subequations}
where $\rho_i^{(0)}$ and $\nu_j^{(0)}$ are constants.

\subsection{Skew deformed discrete AKP  and  2D Toda hierarchy }\label{sec-2-2}

For a lattice equation/system defined on $(n_1,n_2,n_3)\in \mathbb{Z}^3$,
its skew deformation means to represent it in terms of the skew coordinates
$(n=n_1+n_2,n_2,n_3)$.
This has been widely used in the investigation of the continuum limits of
discrete equations, e.g. \cite{NQC-PLA-1983,WC-PA-1987}, also see
\cite[Chapter 5.3.2]{HJN-book-2016} for more details.

Let us denote
\begin{equation}
(n=n_1+n_2, m=n_2, h=n_3),~~ f(n,m,h)=\tau(n-m,m,h),
 \label{eq:coordinates}
\end{equation}
and still denote the shift of $f$ in $n$-direction by tilde, i.e.
\begin{equation}
 \wt f=f(n+1,m,h),\qquad \ut f=f(n-1,m,h).
 \label{eq:new-shifts}
\end{equation}
Thus, in terms of $(n,m,h)$ we have
$\wt\tau=\wt f,  \wh\tau=\wh{\wt f}$, etc,
and from \eqref{eq:lpKP} the skew deformed discrete AKP reads
\begin{equation}\label{2DTL}
 (q-r)f\,\wh{\wb f}+(r-p)\wh f\,\wb f
 +(p-q)\wb{\ut f}\,\wh{\wt f}=0,
\end{equation}
i.e.
\begin{equation}
 \wh f\,\wb f-f\,\wh{\wb f}
 +\frac{q-p}{r-p}\Bigl(f\,\wh{\wb f}-\wb{\ut f}\,\wh{\wt f}\Bigr)=0.
 \label{eq:fully-toda}
\end{equation}
This is nothing but the fully discrete 2D Toda equation in bilinear form,
cf. \cite[equation (N-5)]{DJM-JPSJ-1982-II} (with $a=(r-p)^{-1}, b=q-p$).
To get its soliton solutions one only needs to represent \eqref{eq:rat-discrete-solution}
in terms of \eqref{eq:coordinates}.

Apart from the fully discrete bilinear 2D Toda equation (N-5),
the paper \cite{DJM-JPSJ-1982-II} also presented the
semi-discrete and usual 2D Toda equations, see (N-7) and (N-8) in \cite{DJM-JPSJ-1982-II}, respectively.
Obviously, the semi-discrete  2D Toda equation can be viewed as a result
of the skew continuum limit of the discrete AKP equation \eqref{eq:lpKP}.
So are (N-7) and (N-8). The chain can be illustrated as follows:
\[
 \underset{\substack{\text{bilinear}\\
 \text{discrete AKP}}}{\text{(N-1)}}
 \xrightarrow{\text{skew deformation}}
 \underset{\substack{\text{fully discrete}\\\text{2D Toda}}}{\text{(N-5)}}
 \xrightarrow{\text{~~~~~~}}
 \underset{\substack{\text{semi-discrete}\\\text{2D Toda}}}{\text{(N-7)}}
 \xrightarrow{\text{~~~~~~}}
 \underset{\text{2D Toda}}{\text{(N-8)}}
 \xrightarrow{\text{~~~~~~}}
 \underset{\substack{\text{continuous}\\\text{bilinear KP}}}{\text{(N-4)}}.
\]
Here (N-1), (N-5), (N-7), (N-8), (N-4) stand for the equation numbers in \cite{DJM-JPSJ-1982-II}.

In the following we explain the above continuum limits.

The plane-wave factor for solitons is $\rho_i\times \nu_j$,
of which the general form for the skew deformed equation \eqref{2DTL},
i.e. the fully discrete Toda equation, is
\begin{equation}
\varrho(k,l)= \left(\frac{p-k}{p-l}\right)^{n_1}
 \left(\frac{q-k}{q-l}\right)^{n_2}
 \left(\frac{r-k}{r-l}\right)^{n_3}
 =\left(\frac{p-k}{p-l}\right)^n
 \left(\frac{(q-k)(p-l)}{(p-k)(q-l)}\right)^m
 \left(\frac{r-k}{r-l}\right)^h,
 \label{eq:rat-wave-rewrite}
\end{equation}
where we have taken $(n=n_1+n_2, m=n_2, h=n_3)$.
In order to vanish $m$ and $q$ in the continuum limit, we set
\begin{equation}
 \alpha=q-p,\qquad x=-\alpha m,
 \label{eq:skew}
\end{equation}
and take $\alpha \to 0$, $m\to\infty$ and keep $x$ to be finite.
Noting that (cf. \cite[Chapter 5.3.2]{HJN-book-2016})
\begin{equation}
 \left(\frac{(q-k)(p-l)}{(p-k)(q-l)}\right)^m
 =\left(\frac{1-\frac{\alpha}{k-p}}{1-\frac{\alpha}{l-p}}\right)^{-x/\alpha}
 =\exp\!\left[\frac{x}{k-p}-\frac{x}{l-p}+O(\alpha) \right],
\end{equation}
the plane wave factor \eqref{eq:rat-wave-rewrite} yields
\begin{equation}\label{PWF-2dt-1}
\varrho(k,l)\sim
\varrho_{[n,h]}(k,l):=
 \left(\frac{p-k}{p-l}\right)^n
  \left(\frac{r-k}{r-l}\right)^h
  \exp\!\left[\frac{x}{k-p}-\frac{x}{l-p}\right], ~~~(\alpha \to 0).
\end{equation}
Meanwhile, in the discrete 2D Toda equation \eqref{2DTL}, we have
\begin{equation}
 \wh f=f(n,x-\alpha, h)=f-\alpha f_x+\frac{\alpha^2 }{2!}f_{xx}+ \cdots,
 \label{eq:rat-skew-shifts}
\end{equation}
where we still use $f$ to denote $f(n,x,h)$ without making any confusion,
and  $f_x=\partial_x f$, $f_{xx}=\partial_x^2 f$, etc.
Then, inserting \eqref{eq:rat-skew-shifts} into \eqref{2DTL} and letting $\alpha \to 0$,
from the leading term we get
\begin{equation}
(p-r)\left(f_x\wb f-f\wb f_x\right)
       + f\wb f-\wb{\ut f}\,\wt f=0.
 \label{eq:rat-skew-coeff}
\end{equation}
This is  the semi-discrete 2D Toda equation (N-7) in \cite{DJM-JPSJ-1982-II}
(with $a=(p-r)^{-1}$).
Its soliton solutions can be presented as
\begin{equation}
f(n,x,h)=\det(\bI_N+\bM\bJ),\qquad
 M_{ij}=\frac{\rho_i^{(0)}\nu_j^{(0)}}{k_i-l_j}
 \varrho_{[n,h]}(k_i,l_j).
 \label{eq:rat-semi-solution}
\end{equation}
where $\varrho_{[n,h]}(k,l)$ is defined in \eqref{PWF-2dt-1}.

In the next, to vanish the independent variable $h$,
we introduce $t=-h/r$ and let
$r\to\infty, h\to\infty$ while keeping $t=-h/r$ to be finite.
With this setting, the plane wave factor $\varrho_{[n,h]}(k,l)$ defined in \eqref{PWF-2dt-1}
gives rise to
\begin{equation}\label{PWF-2dt-2}
\varrho_{[n,h]}(k,l)\sim
\varrho_{[n]}(k,l):=
 \left(\frac{p-k}{p-l}\right)^n
   \exp\!\left[\frac{x}{k-p}-\frac{x}{l-p}+t(k-l)\right], ~~~(1/r \to 0).
\end{equation}
We also have
\begin{equation}
 \wb f=f(n,x, t-1/r)=f-\frac{1}{r} f_t+\frac{1 }{2!r^2}f_{tt}+ \cdots,
 \label{eq:rat-skew-shifts-b}
\end{equation}
where, again, we use $f$ to denote $f(n,x,t)$ without making any confusion.
Then, inserting it into equation \eqref{eq:rat-skew-coeff} and letting $1/r \to 0$,
from the leading term we obtain
\begin{equation}\label{eq:rat-toda}
ff_{xt}-f_xf_t +\ut f\,\wt f-f^2 =0,
\end{equation}
which is the bilinear 2D Toda equation, i.e. equation (N-8) in \cite{DJM-JPSJ-1982-II}.
Its soliton solutions are given as
\begin{equation}
f(n,x,t)=\det(\bI_N+\bM\bJ),\qquad
 M_{ij}=\frac{\rho_i^{(0)}\nu_j^{(0)}}{k_i-l_j}
 \varrho_{[n]}(k_i,l_j),
 \label{sol-2dtl}
\end{equation}
where the plane wave factor $\varrho_{[n]}(k,l)$ is defined in \eqref{PWF-2dt-2}.

In addition, one can always introduce the Miwa variables as
\begin{equation}\label{Miwa-var}
x_j=-\frac{1}{j}\alpha^j m,~~~ t_j= -\frac{h}{j r^j },
\end{equation}
in terms of which the plane wave factor \eqref{eq:rat-wave-rewrite} is written as
\begin{equation}\label{PWF-2dt-3}
\varrho(k,l)=
 \left(\frac{p-k}{p-l}\right)^n
  \exp\!\left[\sum_{j=1}^{\infty}\left(\frac{x_j}{(k-p)^j}-\frac{x_j}{(l-p)^j}\right)
  +(k^j-l^j)t_j\right].
\end{equation}
We also introduce
\begin{align}
 \mathbf{x}=(x_1, x_2, x_3, \cdots),~~ \mathbf{t}=(t_1, t_2, \cdots), ~~
 [\alpha]=\left(\alpha, \frac{\alpha^2}{2}, \frac{\alpha^3}{3}, \cdots \right).
  \label{x-t}
\end{align}
Then, the fully discrete 2D Toda equation \eqref{2DTL}
can be expressed as
\begin{align}
& (p-r+\alpha)f(n,\mathbf{x},\mathbf{t})f(n,\mathbf{x}-[\alpha], \mathbf{t}-[r^{-1}])
 +(r-p)f(n,\mathbf{x}-[\alpha], \mathbf{t})f(n,\mathbf{x}, \mathbf{t}-[r^{-1}])\nonumber\\
& ~~~~~
 -\alpha f(n-1,\mathbf{x}, \mathbf{t}-[r^{-1}])f(n+1,\mathbf{x}-[\alpha], \mathbf{t})=0.\label{2DTL-miwa}
\end{align}
This form includes the whole hierarchy of 2D Toda equations
by implementing a Taylor expansion with respect to $(\alpha, 1/r)$:
\begin{equation}
0=\sum_{i,j=0}^{\infty}\alpha^i r^{-j} Q_{i,j},
\end{equation}
where we drop off common factor of $\alpha^s  r^k$ so that the leading term is $Q_{0,0}$.
Each $Q_{i,j}=0$ provides an equation in the 2D Toda hierarchy,
e.g.
$Q_{0,0}=0$ yields \eqref{eq:rat-toda} where $x=x_1, t=t_1$,
and $Q_{1,0}=0$ yields
\begin{equation}\label{2.25}
D_{x_2}D_{t_1} f\cdot f+2 D_{x_1} \ut f\cdot \wt f=0,
\end{equation}
where $D_z$ is the Hirota bilinear operator defined as \cite{Hir-PTP-1974}
\begin{equation}\label{D-Hirota}
 D^{k}_{y}D^{s}_{z} f(y,z) \cdot g(y,z)
 =(\partial_{y}-\partial_{y^{\prime}})^{k}(\partial_{z}-\partial_{z^{\prime}})^{s}
f(y,z)g(y',z')|_{y^{\prime}=y,z'=z}.
\end{equation}
Note that the exponential part in the plane wave factor \eqref{PWF-2dt-3}
indicates the dispersion relations of the 2D Toda hierarchy.
Note also that the Miwa's variables $\{x_j, t_j\}$ must be compatible,
i.e. $\partial_y\partial_z=\partial_z\partial_y$ for $y,z\in \{x_j, t_j\}_{j=1,2,\dots}$.
This means, for example, for the equation \eqref{2.25} that involves $(n,x_1, x_2, t_1)$,
all the outstanding $\{x_j, t_j\}$ should be considered as infinitesimal parameters
that are related to some symmetries.

To get the bilinear KP equation from (N-8), i.e. \eqref{eq:rat-toda},
one can write the plane wave factor $\varrho_{[n]}(k,l)$ as:
\begin{equation}\label{PWF-2dt-2}
\varrho_{[n]}(k,l)=
  \exp\!\left[t(k-l)+\sum^{\infty}_{j=1}(k^j-l^j)\left(y_j-\frac{x}{p^{j+1}}\right)\right],
\end{equation}
where
\begin{equation}
y_j=-\frac{n}{j p^j},
\end{equation}
and rewrite the shifted $f$ in \eqref{eq:rat-toda} as
\begin{equation}\label{2.29}
f(n\pm 1, x,t)=f(\mathbf{y}\mp [p^{-1}], x,t)
=f(\mathbf{y}, x,t)\mp\frac{1}{p}\partial_{y_1}f(\mathbf{y}, x,t)
+\frac{1}{2p^2}(\mp \partial_{y_2}+\partial_{y_1}^2)f(\mathbf{y}, x,t)+\cdots
\end{equation}
where $\mathbf{y}=(y_1,y_2,y_3,\cdots)$.
Meanwhile, introduce
\begin{equation}
X=t+y_1-\frac{x}{p^2},~~ Y=y_2-\frac{x}{p^3}, ~~T =y_3-\frac{x}{p^4}.
\end{equation}
Substituting \eqref{2.29} into \eqref{eq:rat-toda}
and reorganizing the result in terms of the derivatives with respect to $(X,Y,T)$,
from the leading term of $1/p^j$ we obtain the bilinear KP equation
\begin{equation}
(D_X^4-4D_XD_T+3D_Y^2)f \cdot f =0,
\end{equation}
where $f=f(X,Y,T)$.

\section{Elliptic solitons of the 2D Toda equations}\label{sec-3}

Now that the fully discrete 2D Toda equation is
the skew deformation of the discrete AKP equation,
one can easily obtain its elliptic soliton solutions
from those of the discrete AKP equation.
The solutions can be extended to 2D Toda equations with continuous independent variables
through implementing continuum limits or introducing Miwa's variables.

\subsection{Elliptic solitons of the discrete AKP}\label{sec-3-1}

By taking
\[
A=\sigma(\delta)\sigma(\epsilon-\gamma),~~
B=\sigma(\epsilon)\sigma(\gamma-\delta),~~
C=\sigma(\gamma)\sigma(\delta-\epsilon)
\]
in \eqref{eq:kp-gauge}, from the  discrete AKP equation \eqref{eq:parameter-free-kp},
one can get \cite[equation (3.11)]{NA-IMRN-2010}
\begin{equation}
 \sigma(\delta)\sigma(\epsilon-\gamma)\wt\tau\,\wh{\wb\tau}
 +\sigma(\epsilon)\sigma(\gamma-\delta)\wh\tau\,\wt{\wb\tau}
 +\sigma(\gamma)\sigma(\delta-\epsilon)\wb\tau\,\wh{\wt\tau}=0.
 \label{eq:elpKP}
\end{equation}
Here $\sigma$ is the Weierstrass-$\sigma$ function,
and $\delta,\epsilon,\gamma$ serve as the lattice
parameters in $n_1$-, $n_2$- and $n_3$-directions, respectively.
This equation has a seed solution \cite{NA-IMRN-2010}
\begin{equation}
\tau=\sigma(\xi), ~~~ \xi=\delta n_1+\epsilon n_2+ \gamma n_3 +\xi_0,
\end{equation}
with $\xi_0$ being a constant.
Its elliptic $(N,N')$-soliton solution in terms of Cauchy matrix is given by \cite{YN-JMP-2013}
(cf. \cite[for Casoratian form]{LZ-2024})
\begin{subequations}\label{AKP-ell-sol}
\begin{equation}
 \tau=\sigma(\xi)\det(\bI_N+\bM\bJ)
      =\sigma(\xi)\det(\bI_{N'}+\bJ\bM),\qquad
 \label{eq:ell-discrete-solution}
\end{equation}
where $\bJ$ is an arbitrary constant $N'\times N$ matrix,
\begin{equation}\label{M-ell}
\bM=(M_{ij})_{N\times N'},~~~
 M_{ij}=\rho_i\nu_j\Phi_\xi(\kappa_i+\ell_j),
\end{equation}
the elliptic Cauchy kernel is defined as
\begin{equation}
 \Phi_a(b):=\frac{\sigma(a+b)}{\sigma(a)\sigma(b)},
 \label{eq:Phi}
\end{equation}
and $\rho_i,\nu_j$ are
\begin{equation}
 \rho_i=\Phi_\delta(-\kappa_i)^{n_1}\Phi_\epsilon(-\kappa_i)^{n_2}
         \Phi_\gamma(-\kappa_i)^{n_3}\rho_i^{(0)},\qquad
 \nu_j=\Phi_\delta(\ell_j)^{-n_1}\Phi_\epsilon(\ell_j)^{-n_2}
        \Phi_\gamma(\ell_j)^{-n_3}\nu_j^{(0)},
 \label{eq:ell-plane-waves}
\end{equation}
\end{subequations}
with $\kappa_i, \ell_j,  \rho_i^{(0)}, \nu_j^{(0)}\in \mathbb{C}$.

\subsection{Elliptic solitons of the 2D Toda equations}\label{sec-3-2}

As in the previous section, employing the skew deformation \eqref{eq:coordinates},
we get the following equation from \eqref{eq:elpKP}:
\begin{equation}
 \sigma(\delta)\sigma(\epsilon-\gamma)f\,\wh{\wb f}
 +\sigma(\epsilon)\sigma(\gamma-\delta)\wh f\,\wb f
 +\sigma(\gamma)\sigma(\delta-\epsilon)\wb{\ut f}\,\wh{\wt f}=0,
 \label{eq:ell-fully-discrete}
\end{equation}
where the tilde-shifts are described as in \eqref{eq:new-shifts}.
This is the fully discrete 2D Toda equation with `elliptic' coefficients.
Its elliptic soliton solutions can be given by rewriting  \eqref{AKP-ell-sol}
in terms of \eqref{eq:coordinates}.

Similar to the usual soliton case, for elliptic solitons,
the plane wave factor  is $\rho_i\times \nu_j$,
and the general form for the fully discrete 2D Toda equation \eqref{eq:ell-fully-discrete} reads
\begin{align}
\varrho(\kappa,\ell)&= \left(\frac{\Phi_\delta(-\kappa)}{\Phi_\delta(\ell)}\right)^{n_1}
 \left(\frac{\Phi_\epsilon(-\kappa)}{\Phi_\epsilon(\ell)}\right)^{n_2}
 \left(\frac{\Phi_\gamma(-\kappa)}{\Phi_\gamma(\ell)}\right)^{n_3}\nonumber\\
 &
 =\left(\frac{\sigma(\kappa-\delta)\sigma(\ell)}{\sigma(\ell+\delta)\sigma(\kappa)}\right)^n
\left(\frac{\sigma(\kappa-\epsilon)\sigma(\ell+\delta)}{\sigma(\ell+\epsilon)\sigma(\kappa-\delta)}\right)^m
\left(\frac{\sigma(\kappa-\gamma)\sigma(\ell)}{\sigma(\ell+\gamma)\sigma(\kappa)}\right)^h,
 \label{PWF-ell}
\end{align}
where we have taken $(n=n_1+n_2, m=n_2, h=n_3)$.
The scheme for implementing the first continuum limit is to set
\begin{equation}
 \alpha=\epsilon-\delta,\qquad x=-\alpha m,
 \label{eq:skew-ell}
\end{equation}
and take $\alpha \to 0$, $m\to\infty$ and keep $x$ to be finite.
Since
\[
\frac{\sigma(\kappa-\epsilon)}{\sigma(\kappa-\delta)}
=\frac{\sigma(\kappa-\delta-\alpha)}{\sigma(\kappa-\delta)}
=\exp[\ln \sigma(\kappa-\delta-\alpha)-\ln \sigma(\kappa-\delta)],
\]
we have
\begin{equation}
\left(\frac{\sigma(\kappa-\epsilon)\sigma(\ell+\delta)}{\sigma(\ell+\epsilon)\sigma(\kappa-\delta)}\right)^m
=\exp\!\left[\left(\zeta(\kappa-\delta)
+\zeta(\ell+\delta)\right) x + O(\alpha)\right],
\end{equation}
where $\zeta(z)=\partial_z\ln \sigma(z)$ is the Weierstrass-$\zeta$ function,
and then
the plane wave factor \eqref{PWF-ell} yields
\begin{align}
\varrho(\kappa,\ell)\sim
\varrho_{[n,h]}(\kappa,\ell):=&
 \left(\frac{\sigma(\kappa-\delta)\sigma(\ell)}{\sigma(\ell+\delta)\sigma(\kappa)}\right)^n
\left(\frac{\sigma(\kappa-\gamma)\sigma(\ell)}{\sigma(\ell+\gamma)\sigma(\kappa)}\right)^h
  \exp\!\left[\left(\zeta(\kappa-\delta)
+\zeta(\ell+\delta)\right) x \right], ~~(\alpha \to 0).
\label{PWF-2dt-1-ell}
\end{align}
Meanwhile, we also have \eqref{eq:rat-skew-shifts} for $\wh f$.
Thus, we can rewrite $\epsilon=\delta+\alpha$ in \eqref{eq:ell-fully-discrete},
still use $f$ to denote $f=f(n,x,h)$ and it follows that $\wh f$ expands as \eqref{eq:rat-skew-shifts}.
After expanding the equation in terms of $\alpha$,
from the leading term we get
\begin{equation}
f\,\wb f_x-f_x\wb f+(\zeta(\delta)+\zeta(\gamma-\delta))f\wb f
 -\frac{\sigma(\gamma)}{\sigma(\delta)\sigma(\gamma-\delta)}
   \wb{\ut f}\,\wt f=0,
 \label{eq:ell-semi}
\end{equation}
which is the semi-discrete 2D Toda equation whose  coefficients   admit elliptic solitons.
The solution is now formulated as
\begin{equation}
f(n,x,h)=\sigma(\xi)\det(\bI_N+\bM\bJ),\qquad
 M_{ij}= \rho_i^{(0)}\nu_j^{(0)}\Phi_{\xi}(\kappa_i+\ell_j)
 \varrho_{[n,h]}(\kappa_i,\ell_j),
 \label{f-ell-2dtl-1}
\end{equation}
where $\varrho_{[n,h]}(\kappa,\ell)$ is defined in \eqref{PWF-2dt-1-ell} and
$\xi=\delta n -x+\gamma h+\xi_0$.

To go further, we consider the scheme
\begin{equation}
 \gamma\to 0,\qquad h\to\infty,\qquad t=- h\gamma\quad\text{finite}.
 \label{eq:ell-straight-scaling}
\end{equation}
In this turn, the plane wave factor \eqref{PWF-2dt-1-ell} yields
\begin{align}
\varrho_{[n,h]}(\kappa,\ell)\sim
\varrho_{[n]}(\kappa,\ell):=&
 \left(\frac{\sigma(\kappa-\delta)\sigma(\ell)}{\sigma(\ell+\delta)\sigma(\kappa)}\right)^n
  \exp\!\left[\left(\zeta(\kappa-\delta)
+\zeta(\ell+\delta)\right) x +\left(\zeta(\kappa)
+\zeta(\ell)\right) t \right], ~~(\gamma \to 0).
\label{PWF-2dt-2-ell}
\end{align}
The scheme \eqref{eq:ell-straight-scaling} brings the
semi-discrete 2D Toda equation \eqref{eq:ell-semi} to a power series of $\gamma$
and the leading term yields
\begin{equation}
(D_xD_t+2\wp(\delta))f\cdot  f -\frac{2}{\sigma^{2}(\delta)}\ut f\,\wt f=0,
 \label{eq:eToda}
\end{equation}
where $\wp(\delta)$ is the Weierstrass-$\wp$ function
and we still use the same notation $f$ for $f(n,x,t)$ without making confusion.
Its solution is now given by
\begin{equation}
f(n,x,t)=\sigma(\xi)\det(\bI_N+\bM\bJ),\qquad
 M_{ij}= \rho_i^{(0)}\nu_j^{(0)}\Phi_{\xi}(\kappa_i+\ell_j)
 \varrho_{[n]}(\kappa_i,\ell_j).
 \label{f-ell-2dtl-2}
\end{equation}
where $\varrho_{[n]}(\kappa,\ell)$ is defined in \eqref{PWF-2dt-2-ell} and
$\xi=\delta n -x-t +\xi_0$.
We also note that the equation \eqref{eq:eToda} can be normalized to be the
2D Toda equation \eqref{eq:rat-toda} (with $t$ replaced by $-t$) through a transformation
\begin{equation}
f \to \e^{(1-\wp(\delta)) xt }\sigma(\delta)^{n^2} f.
\end{equation}

The fully discrete 2D Toda equation includes the whole hierarchy of 2D Toda equations
that admit elliptic solitons.
To achieve that, we introduce Miwa's variables
\begin{equation}\label{Miwa-var-ell}
x_j=-\frac{1}{j}\alpha^j m,~~~ t_j= -\frac{1}{j} h\gamma^j,
\end{equation}
and write  the plane wave factor \eqref{PWF-ell} as
\begin{subequations} \label{PWF-2dt-3-ell-s}
\begin{equation}\label{PWF-2dt-3-ell}
\varrho(\kappa, \ell)=
 \left(\frac{\sigma(\kappa-\delta)\sigma(\ell)}{\sigma(\ell+\delta)\sigma(\kappa)}\right)^n
  \exp\!\left[\sum_{j=1}^{\infty}\Omega_j(\kappa,\ell)x_j+ \omega_j(\kappa,\ell)t_j\right],
\end{equation}
where
\begin{align}
& \Omega_j(\kappa,\ell)=
\frac{1}{(j-1)!}\left((-1)^{j-1} \zeta^{(j-1)}(\kappa-\delta)
+\zeta^{(j-1)}(\ell+\delta)\right), \label{OM}\\
& \omega_j(\kappa,\ell)=\frac{1}{(j-1)!}\left((-1)^{j-1}\zeta^{(j-1)}(\kappa)+\zeta^{(j-1)}(\ell)\right),
\label{om}
\end{align}
and $\zeta^{(j)}(z)=\partial_z^j\zeta(z)$.
\end{subequations}
Define $\mathbf{x}, \mathbf{t}, [\alpha]$ as in \eqref{x-t}.
Then, the fully discrete 2D Toda equation \eqref{eq:ell-fully-discrete}
can be written as (cf. \cite[equation (2.27)]{SF-arxiv-2026-2})
\begin{align}
& \sigma(\delta)\sigma(\delta+\alpha-\gamma)f(n,\mathbf{x},\mathbf{t})f(n,\mathbf{x}-[\alpha], \mathbf{t}-[\gamma])
 -\sigma(\delta+\alpha)\sigma(\delta-\gamma)f(n,\mathbf{x}-[\alpha], \mathbf{t})f(n,\mathbf{x}, \mathbf{t}-[\gamma])\nonumber\\
& ~~~~~
 -\sigma(\gamma)\sigma(\alpha) f(n-1,\mathbf{x}, \mathbf{t}-[\gamma])f(n+1,\mathbf{x}-[\alpha], \mathbf{t})=0.\label{2DTL-miwa-ell}
\end{align}
Implementing a Taylor expansion with respect to $(\alpha, \gamma)$, we are led to a form
\begin{equation}
0=\sum_{i,j=0}^{\infty}\alpha^i \gamma^{j} \mathcal{Q}_{i,j},
\end{equation}
which includes the whole 2D Toda hierarchy $\{\mathcal{Q}_{i,j}=0\}$.
Here we drop off common factor of $\alpha^s  \gamma^k$ so that the leading term is $\mathcal{Q}_{0,0}$.
In particular, $\mathcal{Q}_{1,0}=0$ yields
\eqref{eq:eToda} where $x=x_1, t=t_1$, and $\mathcal{Q}_{2,0}=0$ (together with $\mathcal{Q}_{1,0}=0$) yields
\begin{equation}
(D_{x_2}D_{t_1}+2\wp'(\delta))f\cdot  f -\frac{2}{\sigma^{2}(\delta)}(D_{x_1}-2\zeta(\delta))\ut f\cdot
\wt f=0.
 \label{eq:eToda-20}
\end{equation}

\begin{remark}
$\{\omega_j\}$ defined in \eqref{om} describe the positive-order dispersion relations
for elliptic solitons.
In contrast, $\{\Omega_j\}$ defined in \eqref{OM} describe the negative-order dispersion relations
for elliptic solitons.
The first negative-order case can be justified by the elliptic solitons of the
2D Toda equation \eqref{eq:eToda}.
Higher order relations are then  justified by comparing the plane wave factors
\eqref{PWF-2dt-3} and \eqref{PWF-2dt-3-ell-s}.
The parameter $\delta$ in $\Omega_j$ is crucial and $\sigma(\delta)$ cannot be zero;
otherwise, there is no difference from the positive-order case.
This parameter acted as the spacing parameter in the $n$-direction if we trace it back in the
continuum limits.
Then we come up with the following definition.

\end{remark}

\begin{definition}\label{def-1}
The exponential part of the plane wave factor \eqref{PWF-2dt-3-ell}
defines the general dispersion relations for elliptic solitons.
In particular, dispersion relations for negative-order  elliptic solitons
are defined by $\{\Omega_j\}$ in \eqref{OM}
where the auxiliary parameter $\delta$ is subject to $\sigma(\delta)\neq 0$.

\end{definition}

\section{Concluding remarks}\label{sec-4}

In this paper we have explored the definition of  negative-order dispersion relations
of elliptic solitons.
The investigation is based on the fact that the fully discrete 2D Toda lattice equation
is nothing but the skew deformation of the discrete AKP equation,
see \eqref{2DTL}  and \eqref{eq:ell-fully-discrete}.
The skew continuum limits of the discrete AKP equation and its elliptic solitons
provide elliptic soliton formula \eqref{f-ell-2dtl-2} for the 2D Toda equation \eqref{eq:eToda}.
The plane wave factor \eqref{PWF-2dt-2-ell} characterizes
 the first negative-order dispersion relation of elliptic solitons.
For the 2D Toda hierarchy \eqref{2DTL-miwa-ell}
in terms of Miwa's variables,
the general dispersion relations of elliptic solitons are characterized by the
plane wave factor \eqref{PWF-2dt-3-ell-s} with coefficients $\{\Omega_j\}$ and $\{\omega_j\}$.
The only difference between $\Omega_j$ and $\omega_j$ is that the parameter $\delta$
is involved in $\Omega_j$.
Thus, one can also make use of the concept ``elliptic $N$th roots of unity''
introduced in \cite{NSZ-CMP-2023}
to implement dimensional reductions for the case of negative-order elliptic solitons,
as done for the positive-order case, cf.\cite{LZ-JNS-2022,NSZ-CMP-2023,LSZ-Non-2025}.
In addition, all the tau functions obtained in this paper, for the discrete, semi-discrete and classical
2D Toda equations, are more general in the sense that the matrix $\bJ$ is of $N'\times N$, not necessary to be square.
One can investigate resonance of elliptic solitons from these forms, cf. \cite{Kodamo-book-2017}.
Finally, we point out that the definition of negative-order dispersion relations of elliptic solitons
will facilitate the research of elliptic solitons for more negative-order integrable systems
and their relatives.

\section*{Acknowledgment}

This work was supported by the National Natural Science Foundation of China (Grant Nos. 12671301,
1241540016, 12271334 and 12471235).

\subsection*{Data availability}

No data was used for the research described in the article.

\end{document}